\documentclass[11pt]{article}
\usepackage[T1]{fontenc}
\usepackage{lmodern}
\usepackage[letterpaper,margin=1in]{geometry}
\usepackage{amsmath,amssymb,amsthm}
\usepackage[hidelinks]{hyperref}
\newtheorem{theorem}{Theorem}[section]
\newtheorem{lemma}[theorem]{Lemma}
\newtheorem{proposition}[theorem]{Proposition}
\newtheorem{corollary}[theorem]{Corollary}
\theoremstyle{definition}

\theoremstyle{remark}

\providecommand{\mathscr}{\mathcal}
\allowdisplaybreaks[2]
\hypersetup{pdftitle={Classical Shellsort with Optimal Expected Comparisons},
pdfauthor={Pang Wei},pdfsubject={Analysis of algorithms},
pdfkeywords={Shellsort, expected comparisons, random gaps, deterministic construction}}
\title{Classical Shellsort with\\Optimal Expected Comparisons}
\author{Pang Wei\\[.25em]{\normalsize\href{mailto:pangweitf@bupt.cn}{\texttt{pangweitf@bupt.cn}}}}
\date{}
\begin{document}
\maketitle
\begin{abstract}
We construct input-independent random gap tables for classical Shellsort
that use $\Theta(n\log n)$ expected key comparisons on every fixed
permutation of $n$ distinct keys. Each table has $O(\log n)$ ordinary
insertion-sort passes, and the count includes unsuccessful stopping
comparisons. The proof establishes a conditional square-root drift for
total absolute displacement: three preparation gaps impose order at
every rank threshold, and a fourth gap is analyzed by combining a
Fourier endpoint estimate with sampling at separated rational frequencies.
Averaging gives a deterministic table with optimal mean cost on uniform
permutations. Using a complete-mean estimator from companion work, we
construct such a table in $\exp(n^{2/3+o(1)})$ bit operations and
polynomial space; a direct exact selector is also provided. The same
drift determines optimal orders under displacement and maximum-gap
restrictions. When a cap $Q$ satisfies $Q\to\infty$ and
$n/(Q\log n)\to\infty$, the optimal random-table worst-input expectation
is asymptotic to $n^2/(2Q)$, whereas the optimal deterministic-table
uniform-input mean is asymptotic to $n^2/(4Q)$. We also give finite-support
samplers and tables combining the optimal mean with a subpolynomial-factor
worst-case guarantee.
\end{abstract}
\section{Introduction}

Can the original Shellsort algorithm attain the information-theoretic
comparison bound by choosing its integer gaps appropriately? The answer
depends on the order of the quantifiers. A fixed gap table must have
some expensive inputs. A table sampled before the input is inspected,
however, can have optimal expected cost on every fixed input. Averaging
this guarantee then produces one deterministic table whose mean cost
is optimal on uniform permutations. This paper establishes these two
statements within classical Shellsort and gives explicit constructions.

An ordinary pass at gap $g$ runs linear insertion sort on each residue
class of array positions modulo $g$. We use this operation throughout.
The only random choices are the common integer gaps; the same sampled
table is used for all keys. We charge every comparison between keys,
including an unsuccessful comparison that terminates an insertion.
In particular, the analysis pays for scanning already ordered chains.

Let $C(H,A)$ denote this complete comparison count on a permutation
$A$ of $n$ distinct keys. Let $\mathcal H_n$ be the finite set of
strictly decreasing tables with entries in $\{1,\ldots,n-1\}$ and final
gap $1$. Define
\[
 \mathcal R_n=\inf_{\mathcal D\text{ on }\mathcal H_n}
       \max_{A\in\mathfrak S_n}\mathbb E_{H\sim\mathcal D}C(H,A),
 \qquad
 \mathcal A_n=\min_{H\in\mathcal H_n}
       \mathbb E_{\Pi\sim\mathrm{Unif}(\mathfrak S_n)}C(H,\Pi).
\]
Every table law in $\mathcal R_n$ is independent of the input. The table
in $\mathcal A_n$ is fixed before the input is drawn and may depend on $n$.

\subsection{Results and their quantifiers}

\begin{theorem}\label{thm:p1-main}
For every $n\ge2$, there is an explicitly sampleable distribution
$\mathcal D_n$ on $\mathcal H_n$ such that
\[
  \text{for every fixed }A\in\mathfrak S_n,\qquad
  \mathbb E_{H\sim\mathcal D_n}C(H,A)=\Theta(n\log n).
\]
The constants are independent of $A$ and $n$. Each realized table has
$O(\log n)$ passes. Consequently
\[
             \mathcal R_n=\Theta(n\log n),
             \qquad \mathcal A_n=\Theta(n\log n).
\]
\end{theorem}

The random-table assertion holds separately for every input chosen
before the gaps are sampled. It does not assert that each realized table
has an $O(n\log n)$ worst-case bound. The deterministic conclusion is
an average-case statement for one table at each length. These distinctions
are necessary: Poonen proved a super-$n\log n$ worst-case lower bound
for every fixed table~\cite{poonen}.

The construction uses geometrically decreasing scales. At each scale,
three preparation gaps and one final gap form a batch of at most four
ordinary passes. There are $O(\log n)$ batches, rather than four passes
in total. The proof establishes a conditional estimate at every possible
entrance state, so successive batches do not require any assumption
that an intermediate array is a fresh random permutation.

\paragraph{Deterministic construction.}
Existence by averaging can be made algorithmic. A deterministic table
with $O(\log n)$ passes and $\Theta(n\log n)$ uniform-input mean can be
constructed in
\[
                \exp(n^{2/3+o(1)})
\]
bit operations and polynomial working space
(Theorem~\ref{rew:fast-selection}). We obtain this current preprocessing
bound by applying the complete-mean estimation theorem from the companion
work~\cite{pang-tradeoffs} to the enumerable support constructed here.
The sorting bound excludes preprocessing. We also retain a self-contained
exact selector with preprocessing
$\exp(O(n\log\log n/(\log n)^2))$ in
Appendix~\ref{rew:exact-selection}. The faster selector improves an
existing deterministic construction; it is not the first passage from
existence to a deterministic algorithm.

\paragraph{Restrictions and additional guarantees.}
The same conditional drift gives sharp order bounds when displacement
or the largest permitted gap is prescribed. If all gaps are at most $Q$,
the two unrestricted-input objectives have order
$\Theta(n\log n+n^2/Q)$. When $Q\to\infty$ and
$n/(Q\log n)\to\infty$, their leading terms differ:
\[
 \inf_{\mathcal D\text{ on }\mathcal H_{n,Q}}
       \max_A\mathbb E_H C(H,A)\sim\frac{n^2}{2Q},
 \qquad
 \min_{H\in\mathcal H_{n,Q}}\mathbb E_\Pi C(H,\Pi)
       \sim\frac{n^2}{4Q}.
\]
Here $\mathcal H_{n,Q}$ denotes the tables capped at $Q$.
Section~\ref{rew:gap-cap} gives the more precise uniform remainder
for the deterministic mean and the necessity of the random-table
asymptotic regime. Appendix~\ref{sec:p1-backbone} constructs distributions
whose every table also has a subpolynomial-factor worst-case bound;
the deterministic extraction preserves that bound. Separate appendices
give finite-support samplers and a necessary randomness bound.

\subsection{Proof architecture}

Our potential is the total absolute displacement
$F(A)=\sum_i|A_i-i|$, after keys are replaced by their ranks. A batch
entering at scale $S$ has normalized potential $w=F(A)/(nS)$.
Its output scale $h$ is comparable to $S$, and its output $A'$ satisfies
\[
 \mathbb E\!\left[\frac{F(A')}{nh}\,\middle|\,A,S\right]
       \le 2^{14}\sqrt{\frac{F(A)}{nS}},
 \qquad
 C_{\rm batch}\le4n+32\frac{F(A)}S.
\]
The first inequality supplies contraction at large normalized error;
the second charges all comparisons. A linear potential in $F/S$
combines the square-root drift and the batch charge, paying $O(n)$ in
expectation per scale and also paying for the terminal gap-$1$ pass.

The contraction is proved at each rank threshold. After three
preparation passes the threshold word is ordered simultaneously in
three directions. Its deviation from the sorted step function has a
bounded height profile. We split this deviation into dyadic height
layers and estimate their Fourier polynomials in two different ways:
directional order bounds the number of interval endpoints, while an
elementary large-sieve estimate controls evaluations at separated
rational frequencies. Averaging the preparation phases and balancing
the two estimates yields a bound linear in the entrance threshold
error. Taking square roots gives the drift.

The order of conditioning is essential. A layer may depend on the
sampled preparation gaps. The endpoint estimate is bounded by entrance
data before averaging the phases; the sampling estimate is applied
conditionally to the actual prepared layer. All thresholds use the
same gaps. Linearity of expectation and concavity then sum the threshold
bounds, without any independence assumption between thresholds.

\subsection{Related work and independent results}

Shell introduced the algorithm in 1959~\cite{shell}. Pratt's gap
construction gives deterministic $O(n\log^2 n)$ worst-case comparisons
\cite{pratt}; Sedgewick surveys the influence of the increment sequence
\cite{sedgewick,sedgewick-open}. Jiang, Li and Vit\'anyi established
average-case lower bounds for fixed tables and isolated the significance
of a logarithmic pass budget~\cite{jlv}. Vit\'anyi later refined the
dependence of average successful moves on the gaps~\cite{vitanyi}.
Our accounting includes the stopping comparisons in addition to moves.

Sanders and Fleischer investigated classical Shellsort with random
gaps experimentally~\cite{sanders}. Empirical work on deterministic
increment families includes Weiss and Hu~\cite{weiss,hu}. Goodrich's
Randomized Shellsort and Zig-zag Sort obtain optimal-order guarantees
using other comparison primitives, including random region matchings
and halvers~\cite{goodrich,zigzag}. Here each pass is the ordinary
insertion-sort operation at one integer gap.

The fixed-input optimal expected order and its deterministic
uniform-average consequence were obtained independently in our
random-gap work and by Du and Wan~\cite{duwan}. Their work also gives
a randomized polynomial-time procedure for finding an average-optimal
table. The existence of that independent public result does not change
the independent origin of the construction and proof presented here.
We make no claim about the order of private discovery or first public
disclosure. Our proof is organized around threshold errors, a layered
Fourier estimate, and amortized complete comparison cost.

The companion paper~\cite{pang-tradeoffs} studies pass--comparison
tradeoffs and deterministic estimation of a table's complete
uniform-input mean. We use its estimator as an explicitly cited tool
for the improved preprocessing bound, rather than duplicating that
paper's tradeoff analysis. Yu studies spectral contraction under
eventually periodic restrictions on permitted gaps~\cite{yu-restricted};
that is a different restriction from the length-dependent maximum-gap
constraint studied here. Few-pass optimal exponents and a generally
optimal fixed worst-case table remain separate questions.

\paragraph{Organization.}
Section~\ref{rew:algorithm} specifies the sampler and its complete
comparison accounting. Section~\ref{rew:threshold-contraction} proves
the conditional contraction. Section~\ref{rew:amortization} proves
Theorem~\ref{thm:p1-main}. Section~\ref{rew:construction} gives the
current deterministic construction. The remaining main sections develop
displacement and gap-cap consequences; the appendices contain the exact
selector, randomness bounds, and the simultaneous worst-case guarantee.

\section{The sampler and complete comparison accounting}\label{rew:algorithm}

We index positions and final ranks by $0,\ldots,n-1$. For a permutation $A$ and a positive integer scale $S$, define
\[
 F(A)=\sum_{i=0}^{n-1}|A_i-i|,\qquad w(A,S)=F(A)/(nS).
\]
The sampler starts at $S=n$. At every scale $S\ge48$, it performs the following batch using fresh random draws.
\begin{enumerate}
\item Draw $B$ uniformly from the integers in $[S/3,S/2]$. Conditional on $B$, draw $U$ uniformly from $\{0,\ldots,B-1\}$.
\item Execute the distinct gaps in $\{B,B+1,B+U\}$ in decreasing order.
\item Conditional on $B$, draw $h$ uniformly from the integers in $[3B/4,7B/8]$, independently of $U$ and the input history given $B$. Execute the $h$-pass and replace $S$ by $h$.
\end{enumerate}
Use fresh randomness at each batch. At $S<48$ execute the $1$-pass and finish. The endpoints in the algorithm specify closed intervals on the integers. There are at least $S/6-1\ge S/8$ possible bases, and at least $B/8-1\ge B/16$ possible final gaps since $B\ge16$. The largest preparation gap is at most $2B-1<S$. The next scale satisfies
\begin{equation}\label{eq:p1-scale}
       S/4\le h\le7S/16,\qquad h<B.
\end{equation}
The bound by $7S/16$ controls the number of batches. All generated tables are strictly decreasing. Although the description places a draw after the preparation passes, all decisions about the table use only the preceding draws and $n$.

\begin{proposition}\label{prop:p1-batch}
Fix an arbitrary batch entrance $(A,S)$ with $48\le S\le n$. Let $A'$ be the output and $C_\beta$ the total comparison cost. Then
\[
 \mathbb E[w(A',h)\mid A,S]\le 2^{14}\sqrt{w(A,S)},\qquad
 C_\beta\le 4n+32n\,w(A,S).
\]
The expectation is over a single common batch of gaps used for all keys.
\end{proposition}

The comparison estimate can be separated from the probabilistic argument. It holds at every state reached by any fixed gap table.

\begin{lemma}\label{lem:p1-comparison}
For $1\le g<n$, let $S_g A$ be the output of an ordinary $g$-pass and let $C_g(A)$ be its number of key comparisons. Then
\[
 F(S_g A)\le F(A),\qquad C_g(A)\le n-g+2F(A)/g .
\]
\end{lemma}
\begin{proof}
Swapping an inverted pair at positions $i<j$ whose ranks are $u>v$ never increases total absolute displacement. The decrease equals twice the length of the intersection of the real intervals $[i,j]$ and $[v,u]$, taking length zero for an empty intersection. This proves the first assertion since a chain insertion sort can be viewed as a sequence of inverted adjacent swaps on the chain.

We use the footrule inequality of Diaconis and Graham \cite{foot}: the inversion count $I(\pi)$ is at most the total absolute displacement. Here is a direct proof. For a nonidentity permutation choose the largest position $i$ with $\pi_i>i$ and put $t=\pi_i$. Every $k>i$ has $\pi_k\le k$. Among $i<k\le t$ there is a $j$ with $\pi_j\le i$, as otherwise all $t-i$ distinct values there would have to lie in $\{i+1,\ldots,t\}$ and $t$ is already taken. Swapping $i,j$ reduces displacement by exactly $2(j-i)$ and reduces inversions by
\[
  1+2\#\{k:i<k<j,\ \pi_j<\pi_k<\pi_i\}\le2(j-i)-1.
\]
Repeat until the identity, which terminates by strict decrease in the nonnegative integer displacement. Summing proves $I(\pi)\le F(\pi)$.

Write $M_g$ for the number of successful shifts during the pass. It is the sum of the inversion counts of the input chains. Apply the preceding bound in chain coordinates, using final chain ranks as targets. Multiplying by $g$ converts local displacement to physical distance. With $p_A(x)$ the position of key $x$ in $A$, this gives
\[
 gM_g\le\sum_x |p_A(x)-p_{S_gA}(x)|
         \le F(A)+F(S_gA)\le2F(A).
\]
There are $n-g$ insertions with a nonempty preceding segment, each with at most one unsuccessful stopping comparison. Successful comparisons correspond to shifts. Adding these charges proves the bound.
\end{proof}

Each gap in a batch is at least $S/4$ and the input displacement never increases. Summing Lemma~\ref{lem:p1-comparison} for at most four passes gives $C_\beta\le4n+32F(A)/S$, the second assertion of Proposition~\ref{prop:p1-batch}.

\section{A uniform threshold contraction}\label{rew:threshold-contraction}
Fix an entrance permutation and a scale before sampling a batch. This
section proves the drift part of Proposition~\ref{prop:p1-batch}.
We first work with one fixed rank threshold. The Fourier estimates are
uniform over every prepared error profile allowed by that entrance;
this uniformity will permit the same random batch to serve all thresholds.

\subsection{Threshold words and the prepared height profile}\label{sec:p1-heights}

Fix a rank threshold $r\in\{1,\ldots,n\}$. Replace each key by the bit indicating that its rank is below $r$. Numeric sorting puts the ones first on each chain. Translate array coordinates by $-r$ and extend the binary array $x$ to $\mathbb Z$ with ones on the left and zeros on the right. The sorted target is $b_i=\mathbf 1_{\{i<0\}}$. The difference $x-b$ has finite support and sum zero. Let
\[
 m_0=\sum_i|x_i-b_i|,\qquad D_0=m_0/S,\qquad T=3D_0.
\]
These are entrance quantities. A binary exchange which moves a one earlier cannot increase the Hamming distance to $b$. Outside sentinels form no inversions, so sorting on the full integer chains agrees exactly with sorting inside the finite array at every pass.

Write $S_s$ for sorting all chains of step $s$. For binary arrays with finite differences from $b$, this operator is coordinatewise monotone. Indeed, on each chain, the change in the number of ones relative to the step profile determines the cutoff of the sorted chain. If one input dominates another entrywise, the cutoff on each chain is at least as far to the right. The operator also commutes with integer translation, which just relabels and reindexes its chains. An array is $t$-sorted precisely when $x_i\ge x_{i+t}$ for every $i$. Applying monotonicity and translation equivariance shows that $S_s$ preserves $t$-sortedness. Thus the prepared array is sorted along $B,B+1$ and $B+U$, including draws for which two directions coincide.

Reuse $x$ for this prepared array and put $e=x-b$. The $B$-chains have integer cutoffs $\delta_a$ given by
\[
   x_{a+Bj}=\mathbf 1_{\{j<\delta_a\}}\qquad (0\le a<B).
\]
Conservation and monotonicity give $\sum_a\delta_a=0$ and
\begin{equation}\label{eq:p1-mass}
      m:=\sum_i |e_i|=\sum_a|\delta_a|\le m_0,\qquad m/B\le T .
\end{equation}
Sortedness along $B+1$ yields $\delta_a-\delta_{a-1}\le1$ for $1\le a<B$, and $\delta_0-\delta_{B-1}\le2$. The second inequality accounts for the extra row crossed at the seam. Set $H=\max_a|\delta_a|$. If the extremum is positive, the value $t$ residues backwards along the circle is at least $H-t-1$ for $1\le t<B$. A negative extremum gives the corresponding upper bound in the forward direction. Summing and using zero total gives
\[
 BH\le B(B-1)/2+B-1,\qquad H\le\lfloor B/2\rfloor .
\]
For $H\ge2$, the extremum and the first $H-2$ residues in the chosen direction contribute at least $H+(H-2)(H-1)/2\ge H^2/4$ to $m$. The same bound holds for $H=0,1$. Define the deterministic integer
\begin{equation}\label{eq:p1-height}
 R=\min\{\lfloor S/2\rfloor,\lfloor\sqrt{2ST}\rfloor\}.
\end{equation}
Then $H\le R$, since $H^2\le4m\le4BT\le2ST$. If $T=0$ or $R=0$, the prepared threshold array already equals $b$. In the threshold estimates below assume $T>0$ and $R\ge1$.

\subsection{A joint preparation-phase estimate}

Use $\|y\|=\min_{k\in\mathbb Z}|y-k|$. For each denominator $2\le q\le S/2$, let $\mathcal A_q$ consist of the integers $1\le a<q$ coprime to $q$. For $a\in\mathcal A_q$, put
\[
 M(a/q)=\max\{\|Ba/q\|,\|(B+1)a/q\|,\|(B+U)a/q\|\}.
\]
Since consecutive integers cannot both be divisible by $q$, $M(a/q)\ge1/q$.

\begin{lemma}\label{lem:p1-phase}
For every such $q$,
\[
 \mathbb E_{B,U}\!\left[\mathbf 1_{\{q\le B\}}
        \sum_{a\in\mathcal A_q}M(a/q)^{-2}\right]\le154q .
\]
\end{lemma}
\begin{proof}
On $M(a/q)\le t$, the two consecutive gaps give $\|a/q\|\le 2t$. There are at most $4tq$ nonzero numerators satisfying this condition. An interval of $N$ consecutive integers contains at most $N/q+1$ representatives of any residue modulo $q$. Since there are at least $S/8$ bases and $q\le S/2$, an individual residue of $B$ has probability at most $1/q+8/S\le5/q$. For $t\ge1/q$, no more than $2\lfloor tq\rfloor+1\le3tq$ residues can satisfy $\|Ba/q\|\le t$ because multiplication by $a$ permutes them. The probability of this event is therefore at most $15t$.

For a fixed $B\ge q$, each residue of $U$ has conditional probability at most $1/q+1/B\le2/q$. Consequently $\|(B+U)a/q\|\le t$ has conditional probability at most $6t$. Taking this conditional probability first gives
\[
 \sum_{a\in\mathcal A_q}\Pr(q\le B,\ M(a/q)\le t)\le\min(q,360qt^3).
\]
For $t<1/q$ the sum vanishes. Now use $M\le1/2$ and $M^{-2}=4+\int_M^{1/2}2t^{-3}\,dt$. Splitting the integral at $1/8$ gives at most
\[
 4q+720q\int_0^{1/8}dt+2q\int_{1/8}^{1/2}t^{-3}\,dt=154q.
\]
\end{proof}

The independent draw of the base $B$ matters in Lemma~\ref{lem:p1-phase}.
For an odd prime $q\ge5$, take $S=12q$ and condition on $B=4q$.
For each nonzero $a\bmod q$, the residue $b=Ua\bmod q$ is uniform and
$qM(a/q)$ is the larger of the absolute values of the centered representatives of $a,b$.
Exactly $8k-2$ such pairs have maximum $k$, for $1\le k\le(q-1)/2$.
Consequently the conditional expectation of the sum in the lemma is
$q\sum_{k=1}^{(q-1)/2}(8k-2)/k^2=\Theta(q\log q)$.
The linear bound averages over both $B$ and $U$ for each fixed batch entrance.

\subsection{Two bounds for the actual random layers}

For a finitely supported array $Y$, let $P_Y(\theta)=\sum_j Y_j\exp(2\pi\mathrm i j\theta)$, with $\mathrm i^2=-1$. Split $e$ into signed layers $e^{L,+},e^{L,-}$ for $L=1,2,4,\ldots$. On
\[
 I_L^+=[B(L-1),B(2L-1)),\qquad I_L^-=[-B(2L-1),-B(L-1))
\]
take the restriction of $e$ to the corresponding interval, and set it to zero elsewhere. These intervals partition the two halflines, with positive errors to the right and negative errors to the left. If $A_L$ denotes the number of occupied $B$-chains in a given signed layer, each such chain has $|\delta_a|\ge L$. In particular, no nonempty layer has $L>R$. By \eqref{eq:p1-mass},
\[
 A_L/B\le d_L:=\min(1,T/L),\qquad \mu_L:=L d_L=\min(L,T).
\]
The layer's squared mass is at most $A_LL$ and its support lies in $BL$ consecutive positions.

Fix a realized pair $(B,U)$ and a direction $s\in\{B,B+1,B+U\}$. On any $s$-chain the occupied sites of the positive layer form an interval. If it is nonempty, its first site lies among the first $s$ sites of the physical interval $I_L^+$. Otherwise its predecessor would lie in that interval and $s$-sortedness would force it to be occupied. This initial strip starts at a $B$-row boundary and contains fewer than $2B$ sites. It meets at most two rows, each with at most $A_L$ occupied sites of the layer. For the negative layer, apply the same reasoning to the last site and the terminal strip of $I_L^-$. When the layer is shorter than the strip, intersect with the layer interval. There are thus at most $2A_L$ nonempty chain intervals. Multiplying $P_Y$ for $Y=e^{L,\pm}$ by $1-\exp(2\pi\mathrm i s\theta)$ leaves only their endpoints, of total absolute weight at most $4A_L$. Since $|1-\exp(2\pi\mathrm i t)|\ge4\|t\|$, choosing the largest of the three phases gives
\begin{equation}\label{eq:p1-ends}
       |P_Y(a/q)|^2/B^2\le d_L^2 M(a/q)^{-2}.
\end{equation}
Both the shape and the number of occupied chains can depend on the random gaps. The factor $d_L$ in this inequality is determined at the entrance.

The following elementary form of the additive large sieve controls the same layer at higher denominators. For the classical large-sieve inequality see Montgomery and Vaughan \cite{sieve}.

\begin{lemma}\label{lem:p1-sampling}
If $P(\theta)=\sum_j u_j\exp(2\pi\mathrm i j\theta)$ has coefficients supported in $N$ consecutive integer positions, and points $\theta_\nu$ on the unit circle have pairwise circular distance at least $\Delta$, with $0<\Delta\le1$, then
\[
 \sum_\nu |P(\theta_\nu)|^2\le(\Delta^{-1}+4N)\sum_j |u_j|^2 .
\]
\end{lemma}
\begin{proof}
Let $G=|P|^2$. On an arc $I$ of length $\Delta$ centered at $\theta_\nu$, integrating $G(\theta_\nu)-G(t)$ separately on each half of the arc gives
\[
 G(\theta_\nu)\le\Delta^{-1}\int_I G(t)\,dt+\tfrac12\int_I |G'(t)|\,dt.
\]
The factor $1/2$ bounds the proportion of integration points whose path to the center traverses any fixed point on either half. Multiply $P$ by a phase factor to center its frequencies about zero. This preserves $G$. The resulting frequencies have absolute value at most $N/2$ and pairwise integer differences even when the center is a half-integer. Orthogonality on an interval of length one gives $\|P'\|_2\le\pi N\|P\|_2$ for this centered polynomial. Thus $\int_0^1|G'|\le2\pi N\sum_j|u_j|^2$. Sum the arc inequalities over their disjoint interiors and use $\pi<4$.
\end{proof}

After the final $h$-pass, the threshold heights relative to $b$ are $z_t=\sum_{i\equiv t\bmod h} e_i$, $0\le t<h$. This identity follows by counting ones relative to the target on each chain before compression. Finite Fourier orthogonality and $\sum_i e_i=0$ give
\[
 V_h:=h^{-1}\sum_{t=0}^{h-1}z_t^2
       =h^{-2}\sum_{a=1}^{h-1}|P_e(a/h)|^2.
\]
For a fixed preparation and a reduced fraction $a/q$, the frequency occurs exactly for $q\mid h$. There are at most $B/q$ possible multiples among positive $h\le B$. The probability weight times $h^{-2}$ is at most $(16/B)(16/(9B^2))(B/q)<32/(B^2q)$, using conditional independence of $h$ given $B$. For dyadic $Q=1,2,4,\ldots$ with $Q<S/2$ define
\begin{equation}\label{eq:p1-bands}
 \mathcal B_Q(Y)^2=
 \mathbb E_{B,U}\!\left[
 \frac{32}{B^2}\sum_{Q<q\le\min(2Q,B)}\frac1q
           \sum_{a\in\mathcal A_q}|P_Y(a/q)|^2\right].
\end{equation}
This is an $L^2$ seminorm in the variables consisting of a realized preparation and a sampled frequency. For the actual random error,
\begin{equation}\label{eq:p1-energy}
                  \mathbb E_{B,U,h}V_h\le\sum_Q \mathcal B_Q(e)^2 .
\end{equation}

We bound \eqref{eq:p1-bands} in two ways for $Y=e^{L,\pm}$. By \eqref{eq:p1-ends} and Lemma~\ref{lem:p1-phase}, each denominator contributes at most $32\cdot154\,d_L^2$. There are at most $Q$ denominators. On the other hand, reduced fractions with denominators in $(Q,2Q]$ have circular separation at least $1/(4Q^2)$, including across zero. Apply Lemma~\ref{lem:p1-sampling} conditionally for each realized layer, with $N=BL$, squared mass at most $A_LL$, and $1/q\le1/Q$. This gives, respectively,
\[
 \mathcal B_Q(Y)^2\le4928\,\mu_L^2Q/L^2,\qquad
 \mathcal B_Q(Y)^2\le128\,\mu_L(L/Q+3Q/S).
\]
Indeed the second conditional bound is $128(A_LL/B)(L/Q+Q/B)$, and $B\ge S/3$. Taking the smaller estimate and using $\sqrt{x+y}\le\sqrt x+\sqrt y$ gives
\begin{equation}\label{eq:p1-twobounds}
 \mathcal B_Q(e^{L,\pm})\le72\left[
      \min\left(\mu_L\sqrt Q/L,\sqrt{\mu_LL/Q}\right)
                     +\sqrt{3\mu_L Q/S}\right].
\end{equation}

\subsection{Summing the bands without a logarithmic loss}

First consider the minimum appearing in \eqref{eq:p1-twobounds}. Set $L=2^j$ and $Q=2^k$, and put
\[
 \eta_j=(3j-\log_2\mu_L)/2,\qquad v_j=\mu_L^{3/4}2^{-j/4}.
\]
The two terms are equal at $k=\eta_j$, with common value $v_j$. Their geometric progression on either side gives
\[
 \min\left(\mu_L\sqrt Q/L,\sqrt{\mu_LL/Q}\right)=v_j2^{-|k-\eta_j|/2}.
\]
As a sequence in all integer $k$, the factor on the right has squared norm at most $6$, by comparing to $2\cdot 2^{-|k-\lfloor\eta_j\rfloor|}$ after squaring. For $L\le T$ one has $v_j=\sqrt L$ and the dyadic sum is less than $4\sqrt T$. For $L>T$, one has $v_j=T^{3/4}L^{-1/4}$ and the sum is less than $7\sqrt T$, using $2^{-1/4}<6/7$. This estimate also holds when $T<1$, since then $T^{3/4}\le\sqrt T$. By the triangle inequality in $\ell^2$ over the bands and allowing both signs,
\begin{equation}\label{eq:p1-mainterm}
 \sum_Q\left[\sum_{L,\pm}
   \min\left(\mu_L\sqrt Q/L,\sqrt{\mu_LL/Q}\right)\right]^2
       \le6(22\sqrt T)^2 <4096T .
\end{equation}
Here the right-hand side bounds even the sums extended to all $j\ge0$ and all $k\in\mathbb Z$.

For $Q\le R$ the background term in \eqref{eq:p1-twobounds} can be summed up to the last possible occupied layer. The layers $L\le T$ form a geometric sum. Among $T<L\le R$ there are at most $1+\log_2^+(R/T)$ dyadic values, where $\log_2^+(z)=\max(0,\log_2 z)$. Thus
\[
 \sum_{L\le R,\pm}\sqrt{\mu_L}
      \le2\sqrt T\,[5+\log_2^+(R/T)] .
\]
Since $\sum_{Q\le R}Q<2R$,
\begin{align}
 \sum_{Q\le R}\left[\sum_{L\le R,\pm}\sqrt{3\mu_LQ/S}\right]^2
 &\le24T(R/S)[5+\log_2^+(R/T)]^2
 \le 588T .\label{eq:p1-background}
\end{align}
For the last inequality let $x=R/S\le1/2$. Equation~\eqref{eq:p1-height} gives $R/T\le2/x$. Writing $x=2^{-1-y}$ with $y\ge0$ bounds the bracketed expression times $x$ by $2^{-1-y}(7+y)^2\le49/2$, since this last function decreases on $[0,\infty)$.

For high bands $Q>R$, apply the sampling lemma just once to the entire error $e$ in each preparation. Its support is contained in $[-BR,BR)$ and its squared mass is $m\le BT$. The corresponding integrand in \eqref{eq:p1-bands} is at most
\[
  256T(R/Q+Q/B)\,\mathbf 1_{\{Q<B\}} .
\]
Summing dyadic $R<Q<B$ costs less than $4$ for the two geometric series together. This estimate applies before averaging over $B,U$, and hence gives
\begin{equation}\label{eq:p1-high}
                     \sum_{Q>R}\mathcal B_Q(e)^2\le1024T .
\end{equation}
The use of a single support estimate at high frequencies avoids summing a background allowance separately for every active height layer, which would introduce a scale-dependent factor.

For $Q\le R$ apply the triangle inequality in the joint seminorm \eqref{eq:p1-bands}, then \eqref{eq:p1-twobounds} and $(x+y)^2\le2(x^2+y^2)$. By \eqref{eq:p1-energy} and \eqref{eq:p1-mainterm}--\eqref{eq:p1-high},
\[
 \mathbb E V_h\le [1024+2\cdot72^2(4096+588)]T <2^{26}T .
\]
All the preceding estimates are conditional on the fixed batch entrance and fixed threshold. They permit the prepared layer at each $(B,U)$ to be any layer obeying the established mass, height and sortedness restrictions.

After the $h$-pass the normalized Hamming error for this threshold is $D_{\rm out}=h^{-1}\sum_t|z_t|$. Cauchy--Schwarz on residue classes and then on the probability space gives
\[
         \mathbb E D_{\rm out}\le\sqrt{\mathbb E V_h}
                        \le 2^{14}\sqrt{D_0},
\]
since $T=3D_0$. The total absolute displacement of a permutation equals the sum of the Hamming errors of its threshold projections. A key at $i$ with rank $j$ contributes one at exactly $|i-j|$ thresholds. Include the zero-error threshold $r=n$. At entrance and exit, $w$ is exactly the average of the normalized errors over these $n$ thresholds, with the respective common denominators $S,h$. Even though all thresholds use the same gaps, linearity of expectation and concavity of the square root give
\[
 \mathbb E w(A',h)
 \le \frac{2^{14}}{n}\sum_{r=1}^n\sqrt{D_{0,r}}
 \le2^{14}\sqrt{w(A,S)} .
\]
This establishes the drift assertion of Proposition~\ref{prop:p1-batch}.

\section{Amortization and optimality}\label{rew:amortization}
The contraction just proved is conditional on an arbitrary entrance
state. We now apply it to the actual history of successive batches.
The potential also pays for the final ordinary insertion pass; no
unaccounted cleanup step is appended to the algorithm.

\begin{proposition}\label{prop:p1-total}
Let $b(n)$ be the least nonnegative integer $k$ with $n(7/16)^k<48$. For every input $A$ the total comparison count $C$ satisfies
\[
   \mathbb E C \le 96F(A)/n+n+(4+36\cdot 2^{28})n\,b(n).
\]
\end{proposition}
\begin{proof}
Put $a=2^{14}$ and use potential $P(A,S)=96F(A)/S=96nw$. Conditional on the current full history, fresh sampling gives Proposition~\ref{prop:p1-batch} for that fixed entrance. Therefore
\[
 \mathbb E[C_\beta+P(A',h)-P(A,S)\mid{\rm history}]
 \le n[4-64w+96a\sqrt w]\le n(4+36a^2).
\]
The last bound maximizes the quadratic in $\sqrt w$. Once $S<48$, the final $1$-pass costs at most $n+2F(A)\le n+96F(A)/S$. Set the potential of the finished process to zero. The final amortized charge is at most $n$. By \eqref{eq:p1-scale}, the number of completed batches is always at most $b(n)$. Equivalently, sum the batch bound for the first $b(n)$ opportunities, charging zero on inactive opportunities and holding the terminal pre-insertion state fixed there. Then charge one final insertion pass. The potential terms telescope from the starting value $96F(A)/n$.
\end{proof}

\subsection{The two optimal expected-cost objectives}

Since $F(A)\le n(n-1)$ and $b(n)=O(\log(n+1))$, Proposition~\ref{prop:p1-total} gives the asserted pointwise upper bound. For the same particular distribution, every sufficiently large $n$ and every input actually require $\Omega(n\log n)$ comparisons on every sampled table. After $t$ batches the scale is at least $n/4^t$, so termination requires $t>\log_4(n/48)$. Each batch includes an $h$-pass with $h\le7n/16$ and at least $n-h$ comparisons, one for each noninitial key in its chain. Proposition~\ref{prop:p1-scan-budget} below gives a general lower bound on the mean scan cost of any table law with optimal uniform-input mean.

To prove a lower bound valid for \emph{every} distribution on tables, take $\Pi$ uniform on all $n!$ permutations. For a fixed correct deterministic comparison sort, distinct input orders require distinct leaves of its comparison decision tree. The average depth is at least $\log_2(n!)$ by the binary prefix inequality. As every fixed $H$ sorts correctly, integrating this lower bound over any independently sampled $H$ and then maximizing over the input gives
\[
       \max_A \mathbb E_H C(H,A)\ge \mathbb E_{H,\Pi} C(H,\Pi)
                 \ge \log_2(n!).
\]
The pointwise upper bound also gives a fixed table for each prescribed input law. Let $\mu$ be any distribution on the permutations of length $n$, sampled independently of the gaps. Two finite averages give
\[
 \min_{H\in{\rm supp}(\mathcal D_n)} {\mathbb E}_{A\sim\mu} C(H,A)
 \ \le\ {\mathbb E}_{A\sim\mu}{\mathbb E}_{H\sim\mathcal D_n} C(H,A)
 \ \le\ K n\log n
\]
for an absolute $K$ and $n\ge2$. Taking $\mu$ uniform selects one deterministic table for that length. Its average cost is at least $\log_2(n!)$ by the same decision-tree argument. This proves both equalities in Theorem~\ref{thm:p1-main}.

\section{Deterministic construction from the gap distribution}
\label{rew:construction}

The distribution in Theorem~\ref{thm:p1-main} supplies a good fixed
table by averaging.  We now make this choice algorithmic using the
complete-mean evaluation theorem of the companion paper
\cite{pang-tradeoffs}.  Write
\[
 \overline C(H)=\mathbb E_{\Pi}C(H,\Pi),
\]
where $\Pi$ is a uniform permutation and $C$ includes the unsuccessful
comparisons that terminate insertions.  Construction time is measured
in bit operations as a function of the numerical array length $n$;
it is separate from the comparison cost of subsequently sorting with
the chosen table.

\subsection{The companion mean oracle and support extraction}

We use the following established result in its uniform form.
For every legal complete table $H$ on $n\ge2$ keys, a deterministic
algorithm computes a rational $\widehat C(H)$ such that
\begin{equation}
 |\widehat C(H)-\overline C(H)|\le1
 \label{rew:oracle-error}
\end{equation}
in $\exp(n^{2/3+o(1)})$ bit operations and polynomial working space
\cite[Theorem~2.1]{pang-tradeoffs}.  The theorem permits any number of
passes allowed by a strictly decreasing table.  Its conclusion concerns
the complete cost of ordinary insertion passes.

The companion proof follows a marked original key through two coupled
Boolean evaluations of each true prefix.  These evaluations express
both successful comparisons and the events determining the final
unsuccessful comparison.  At dyadic thresholds they have comparator
circuits with $O(n\log n)$ wires.  Enumerating the seeds of the
Cavalar--Lu generator~\cite{cavalar-lu} and controlling the threshold integration gives
\eqref{rew:oracle-error}; the full reduction and its error analysis
are proved in \cite[Section~2]{pang-tradeoffs}.  We use that theorem
here as an input.

The associated support-extraction principle
\cite[Theorem~2.8]{pang-tradeoffs} takes the following form.

\begin{proposition}[Selection within an enumerable support]
\label{rew:extraction}
Let $\mathcal S_n$ be a nonempty family of legal complete tables that
can be enumerated in $\exp(O(\log^2 n))$ bit operations and polynomial
working space.  A deterministic algorithm selects $H_n\in\mathcal S_n$
with
\begin{equation}
 \overline C(H_n)\le\min_{H\in\mathcal S_n}\overline C(H)+2
 \label{rew:within-support}
\end{equation}
in $\exp(n^{2/3+o(1)})$ bit operations and polynomial working space.
In particular, if an input-independent distribution supported on
$\mathcal S_n$ has joint mean at most $B_n$, then
$\overline C(H_n)\le B_n+2$.  Every property shared by all tables
in $\mathcal S_n$ is preserved.
\end{proposition}

\begin{proof}
Enumerate the tables, evaluate $\widehat C$ for each, and retain a
minimizer, with a fixed lexicographic rule for ties.  If $H^*$ minimizes
the true mean within the support, then
\[
 \overline C(H_n)\le\widehat C(H_n)+1
       \le\widehat C(H^*)+1\le\overline C(H^*)+2.
\]
Averaging over the stated distribution gives
$\overline C(H^*)\le B_n$.  Its individual probabilities need not
be computed.  The number of oracle calls is at most
$\exp(O(\log^2 n))$, which is absorbed in the oracle's running time.
Sequential enumeration retains only the current best table and its
rational estimate, so the working space stays polynomial.  Membership
in $\mathcal S_n$ proves the final assertion.  Repeated tables in an
enumeration do not affect either the guarantee or this analysis.
\end{proof}

The minimum in \eqref{rew:within-support} is over the specified
support.  This procedure does not enumerate all $2^{n-2}$ legal tables
within the stated time.  Its useful feature is that a proved
distribution identifies a sufficiently small support containing a
table of the desired mean cost.

\subsection{An average-optimal deterministic table}

\begin{theorem}[Faster deterministic selection]
\label{rew:fast-selection}
For every $n\ge2$, a deterministic algorithm constructs a legal table
$H_n$ with $O(\log(n+1))$ passes and
\[
                  \overline C(H_n)=\Theta(n\log n).
\]
The construction uses $\exp(n^{2/3+o(1)})$ bit operations and
polynomial working space.
\end{theorem}

\begin{proof}
Take $\mathcal S_n$ to be the support of the batch sampler in
Theorem~\ref{thm:p1-main}.  Its entrance scale decreases by a factor
at most $7/16$ at each batch, so a trajectory contains $O(\log n)$
batches.  Each batch chooses three integers $B,U,h$, each with at most
$n$ possible values.  Consequently there are at most
$n^{O(\log n)}=\exp(O(\log^2 n))$ trajectories.

They can be enumerated by a depth-first traversal of the integer
choices.  At a node the legal intervals and the next scale are
computed from $n$ and the preceding choices alone.  The gaps of a
trajectory, including removal of repeated preparation gaps and the
terminal $1$-pass, are obtained in polynomial time.  The traversal
stores $O(\log n)$ triples of $O(\log n)$ bits each.  Thus the support
meets the time and space hypotheses of
Proposition~\ref{rew:extraction}, even when several trajectories give
the same table.

The pointwise upper bound of Theorem~\ref{thm:p1-main}, averaged over
$\Pi$, gives joint mean $O(n\log n)$.  Extraction therefore selects
a table with mean $O(n\log n)+2$ and preserves its pass bound.  Since
every fixed table sorts all $n!$ input orders, its mean comparison
depth is at least $\log_2(n!)=\Omega(n\log n)$.  This proves the
matching lower bound.  The finitely many small lengths can use direct
enumeration.
\end{proof}

Proposition~\ref{prop:p1-selection} gives a self-contained construction
by exact threshold-count-vector evaluation in
$\exp(O(n\log\log n/(\log n)^2))$ bit operations and polynomial
space.  Its proof is retained in the appendix.  Theorem~\ref{rew:fast-selection}
improves that preprocessing guarantee through the companion mean
oracle, since
\[
 n^{2/3+o(1)}=o\!\left(\frac{n\log\log n}{(\log n)^2}\right).
\]
Both constructions select one table before the input is supplied.
Their sorting guarantee is a mean over uniform permutations.

\subsection{Preserving the uniform worst-case guarantee}

The same selection also retains the additional guarantee of
Theorem~\ref{thm:p1-backbone}.

\begin{corollary}
\label{rew:fast-backbone}
Fix $\varepsilon>0$.  A deterministic algorithm constructs a table
$H_{n,\varepsilon}$ with $O_\varepsilon(\log n)$ passes such that
\[
 \overline C(H_{n,\varepsilon})=\Theta_\varepsilon(n\log n),
 \qquad
 \max_A C(H_{n,\varepsilon},A)
 \le n\,2^{\varepsilon\sqrt{\log_2 n}
                         +O_\varepsilon(\log\log n)}.
\]
For each fixed $\varepsilon$, the construction uses
$\exp(n^{2/3+o(1)})$ bit operations and polynomial working space.
\end{corollary}

\begin{proof}
Use the support of the random construction in
Theorem~\ref{thm:p1-backbone}.  Its scaled Pratt prefix and its
two-generator gap set are determined by $n$ and $\varepsilon$.
The remaining choices are the integers $B,U,h$ in $O(\log n)$
batches.  Each batch's allowed probe class is determined by the
preceding scale, $B,U$, and the fixed gap set; it can be found by
enumerating the at most $n$ candidate probes.  The prescribed
largest-class choice and its tie rule introduce no further branching.
The fixed gaps, their interleaving with the random gaps, and the
removal of repetitions can all be computed in polynomial time.
Hence all trajectories can be enumerated in
$n^{O_\varepsilon(\log n)}$ time and polynomial space.

Theorem~\ref{thm:p1-backbone} bounds the comparison cost on every
fixed input in expectation over this support, and bounds the worst
input of every support member by the displayed expression.  Apply
Proposition~\ref{rew:extraction}.  Averaging supplies the optimal
uniform mean up to the additive two, while membership in the support
preserves both the worst-case bound and the pass count.  The comparison
decision-tree lower bound again gives the matching mean order.
\end{proof}

The averaging step and the preservation step serve different purposes:
the former selects the uniform-input mean, while the latter retains
guarantees already true of every table in the support.  The resulting
table is fixed for all inputs of a given length; the pointwise
randomized expectation is not itself a worst-input guarantee for that
single table.

\section{What the same drift implies under input restrictions}\label{rew:restrictions}
The batch theorem does not require its initial scale to equal $n$.
This flexibility determines the effect of known displacement and
quantifies the cost of restarting after one set of chains has been sorted.
We first record why a table optimized for the full uniform input law
cannot automatically exploit a nearly sorted input.

\subsection{The unavoidable scan budget}
\begin{proposition}\label{prop:p1-scan-budget}
Let \(H\) be any input-independent random table. If \(\mathbb E_{H,\Pi}C(H,\Pi)\le K n\ln n\) on a uniform random permutation, then
\[
  \mathbb E_H C(H,\mathrm{id})=\Theta_K(n\log n),
  \qquad \mathbb E_H C(H,A)=\Omega_K(n\log n)
     \quad\hbox{for every fixed } A .
\]
\end{proposition}
\begin{proof}
For a fixed table let \(s(H)=\sum_{g\in H}(n-g)\), the number of insertions with a nonempty preceding chain segment. Each requires at least one comparison. On the identity each requires exactly one. Record the number of successful shifts at each of these \(s(H)\) insertions. The records determine the input: from the sorted output, undo each insertion in reverse order by moving the key at the recorded insertion position back to its original slot \cite{jlv}. The sum of the records is the total number \(M\) of shifts.

Fix \(0<z<1\). Conditional on \(H\), give each record coordinate the reference law \(\Pr(j)=(1-z)z^j\), independently. Under this product law the \(n!\) distinct record vectors have total probability at most one. Their geometric mean is therefore at most \(1/n!\). Take negative logarithms and average over the table to get
\[
 \ln(n!)\le \mathbb E_H s(H)\ln\frac{1}{1-z}
             +\mathbb E_{H,\Pi}M\ln\frac1z .
\]
Since \(M\le C\), choosing \(z=\exp(-1/(4K))\) bounds the second term by \(n\ln n/4\). For all sufficiently large \(n\), \(\ln(n!)\ge n\ln n/2\). This gives the lower bound on \(\mathbb E_H s(H)\); its upper bound follows from \(s(H)\le C(H,\Pi)\) on every input. The asserted comparisons follow by the first two observations.
\end{proof}

\subsection{A known displacement budget}
Here the displacement promise is known before sampling the table;
the gap choices still do not inspect the input itself.
\begin{corollary}\label{cor:p1-displacement}
Let \(n\ge2\), \(0\le D\le n-1\), and \(\mathcal A_D=\{A:F(A)\le nD\}\). If \(D\) is known before the gaps are sampled, an input-independent distribution achieves \(\Theta(n\log(2+D))\) expected comparisons on each \(A\in\mathcal A_D\), with absolute constants. This order is optimal both for the maximum over \(\mathcal A_D\) of the expected cost and for the mean cost of a deterministic table on a uniform member of \(\mathcal A_D\).
\end{corollary}
\begin{proof}
Start the sampler at \(S_0=\max(1,\lceil D\rceil)\). The batch estimates hold for every entrance scale. The proof of Proposition~\ref{prop:p1-total} gives initial potential \(96F(A)/S_0\le96n\) and \(O(\log(2+D))\) batches. Each realized run also incurs at least \(n-1\) comparisons on its final pass. For \(S_0\ge48\) it executes more than \(\log_4(S_0/48)\) batches by \eqref{eq:p1-scale}, each costing at least \(9n/16\) comparisons. Averaging over the uniform law on \(\mathcal A_D\) selects a deterministic table with the same upper bound.

For the lower bound on the two optima set \(k=\min(n,\lfloor D\rfloor+1)\). Independently permute each of \(\lfloor n/k\rfloor\) consecutive full blocks of \(k\) ranks and fix the remaining ranks. Each key moves at most \(k-1\), so \(|\mathcal A_D|\ge(k!)^{\lfloor n/k\rfloor}\). The mean depth of a comparison decision tree on the uniform law on the entire set is at least \(\log_2|\mathcal A_D|\). When \(k\ge2\), this gives \(\Omega(n\log k)\) by \(\lfloor n/k\rfloor\ge n/(2k)\) and \(\log(k!)=\Omega(k\log k)\). For bounded \(D\), the final scan gives \(\Omega(n)\). The same uniform-input lower bound holds after averaging over any independent random table, hence also after maximizing over the input.
\end{proof}

\subsection{Combining displacement and a maximum gap}
\begin{corollary}\label{cor:p1-capped}
Fix \(1\le Q<n\) and \(0\le D\le n-1\). Restrict all tables to gaps at most \(Q\), and let \(\Pi_D\) be uniform on \(\mathcal A_D=\{A:F(A)\le nD\}\).
Both the minimum, over random tables independent of the input, of \(\max_{A\in\mathcal A_D}\mathbb E_H C(H,A)\), and the minimum, over deterministic tables, of \(\mathbb E_{\Pi_D}C(H,\Pi_D)\) have order
\[
               \Theta\!\left(n\log(2+D)+\frac{nD}{Q}\right).
\]
The constants are absolute. In particular both criteria on the full permutation space have order \(\Theta(n\log n+n^2/Q)\). Thus a deterministic table can attain optimal uniform-input mean order with a cap of order \(n/\log n\), and every such table needs a largest gap of at least this order.
\end{corollary}
\begin{proof}
Start the sampler at \(S_0=\min\{Q+1,\max(1,\lceil D\rceil)\}\). Every batch gap is strictly below its entrance scale and the terminal gap is \(1\), so the cap is respected. The telescoping argument of Proposition~\ref{prop:p1-total} costs \(O(n\log(2+D)+F(A)/S_0)\), giving the upper bound on every member of \(\mathcal A_D\). Averaging over \(\Pi_D\) selects a deterministic table.

For the lower bound each successful shift at gap \(h\le Q\) moves two keys by \(h\), so it reduces \(F\) by at most \(2Q\). Every table therefore costs at least \(F(A)/(2Q)\). Corollary~\ref{cor:p1-displacement} gives the \(n\log(2+D)\) lower bound for the uniform law. It suffices to show that a uniform member of \(\mathcal A_D\) has mean displacement \(\Omega(nD)\) for \(D\ge1024\). Smaller \(D\) are covered by the logarithmic term since \(Q\ge1\).

Put \(k=\lfloor D\rfloor+1\le n\) and partition the positions as evenly as possible into \(\lceil n/k\rceil\) consecutive blocks. Each size lies between \(k/3\) and \(k\), since the mean size is at least \(k/2\). All within-block permutations are in \(\mathcal A_D\), and \(s!\ge(s/e)^s\) gives \(|\mathcal A_D|\ge(k/(3e))^n\). For \(t=\lfloor nD/256\rfloor\), record the sign and magnitude of the displacement at each position. This determines the permutation, so at most \(2^n\binom{n+t}{n}\le[2e(1+D/256)]^n\) permutations have displacement at most \(t\). Their share of \(\mathcal A_D\) is at most \([6e^2(1/D+1/256)]^n<2^{-n}\). This proves the mean displacement bound. The uniform lower bounds apply to every deterministic table, hence also to the maximum expected cost of every independent table law. Taking \(D=n-1\) gives the full-space formula.
\end{proof}

\subsection{Restarting from sorted chains}
The next result concerns the actual state produced by sorting the
original uniform permutation on its $g$-chains. It does not replace
that state with independent samples at a later pass.
\begin{proposition}\label{prop:p1-restart}
Let $2\le g\le n$. Sort a uniform permutation along its $g$-chains, with $g=n$ denoting an empty preparation. Over all deterministic tables using only smaller gaps and ending at $1$, the minimum expected number of remaining key comparisons is
\[
             \Theta\!\left(n\log g+n\sqrt{n/g}\right),
\]
with absolute constants.
\end{proposition}
\begin{proof}
Let $\ell_a$ be the length of chain $a$. At rank threshold $r$ the count $K_a$ of low keys in chain $a$ is hypergeometric with mean $\ell_a r/n$ and variance at most $\ell_a/4$. The first $r$ physical positions contain $k_a^*$ positions of this chain, with $|k_a^*-\ell_a r/n|\le2$. Both configurations on the chain are initial segments after the preparation. Their symmetric difference has mean at most $\sum_a(2+\sqrt{\ell_a}/2)=O(\sqrt{ng})$. Summing over all thresholds gives $\mathbb EF=O(n\sqrt{ng})$. Start the random batches at scale $S=g$. The potential calculation in Proposition~\ref{prop:p1-total} begins with mean potential $96\mathbb EF/g$ and uses $O(1+\log g)$ batches. Averaging gives a deterministic suffix with the claimed upper bound, including when $g<48$ and the only pass is $1$.

The prepared input is uniform on all interleavings of its sorted chains. There are at least $(g!)^{\lfloor n/g\rfloor}$ such arrays: permute each consecutive block of $g$ consecutive ranks within its own row of $g$ positions, leaving the final partial row fixed. Thus the decision-tree lower bound is $\Omega(n\log g)$.

For $g\le n/2$, give the original keys independent uniform values and mark a key from chain $a$. Conditional on its value $u$, let $X$ and $Y$ count smaller keys inside and outside that chain. These counts are independent binomials with parameters $(\ell_a-1,u)$ and $(n-\ell_a,u)$. The signed difference between its prepared position and its rank is $D=a+(g-1)X-Y$. For $1/4\le u\le3/4$ take an independent conditional copy $D'$ and put $Z=D-D'$. Its variance $V$ is of order $ng$, since $\ell_a-1\ge n/(3g)$ and $g\ge2$. Writing $Z$ as a sum of independent centered summands of magnitude at most $g$ gives $\mathbb E Z^4\le3V^2+g^2V$. Thus
\[
   2\mathbb E(|D|\mid u)\ge \mathbb E|Z|
     \ge V^{3/2}/(\mathbb E Z^4)^{1/2}=\Omega(\sqrt{ng}),
\]
where the moments of $Z$ are conditional on $u$. Integration and summation over the marked keys give $\mathbb EF=\Omega(n\sqrt{ng})$. A successful shift at a gap below $g$, viewed as a swap of adjacent keys on its chain, reduces $F$ by at most $2g$. Reaching $F=0$ therefore requires $\Omega(n\sqrt{n/g})$ expected shifts. For $g>n/2$ this term is already bounded by the entropy term.
\end{proof}

\section{Sharp leading terms under a maximum gap}\label{rew:gap-cap}

Let \(\mathcal H_{n,Q}\) consist of the tables in \(\mathcal H_n\) whose
largest gap is at most the integer \(Q\), where \(1\le Q<n\). Write
\[
 R(n,Q)=\inf_{\mathcal D\ {\rm on}\ \mathcal H_{n,Q}}
             \max_A \mathbb E_{H\sim\mathcal D} C(H,A),
 \qquad
 D(n,Q)=\min_{H\in\mathcal H_{n,Q}}\mathbb E_\Pi C(H,\Pi),
 \qquad m=n/Q .
\]
Here \(\mathcal D\) is independent of the input, and \(\Pi\) is uniform
on all permutations. Corollary~\ref{cor:p1-capped} gives the order of
both quantities. Their leading constants differ when the first pass
dominates the cost.

\begin{theorem}\label{thm:p1-capped-constants}
If \(Q\to\infty\) and \(m/\ln n\to\infty\), then
\[
                         R(n,Q)\sim \frac{n^2}{2Q}.
\]
Uniformly over \(2\le Q<n\), as \(n\to\infty\),
\[
 D(n,Q)=\frac{n^2}{4Q}
           +\Theta\!\left(n\bigl(\log Q+\sqrt m\bigr)\right).
\]
In particular \(D(n,Q)\sim n^2/(4Q)\) whenever \(m/\ln n\to\infty\),
including sequences on which \(Q=1\).
\end{theorem}

\begin{proof}
Put \(K_h=\sum_{j\ge1}(n-jh)_+\), the total number of pairs in the
\(h\)-chains. Comparing this decreasing sum with its integral gives
\(n^2/(2h)-n\le K_h\le n^2/(2h)\). A first pass at \(h\) costs at most
\(K_h+n\) comparisons. The reverse permutation incurs exactly \(K_h\)
successful comparisons for every \(h\), while the uniform permutation
incurs \(K_h/2\) in expectation. In particular the same reverse input
gives \(R(n,Q)\ge K_Q\) for every choice of the table law.

For the upper bound on \(R\), choose \(h\) uniformly from the largest
\[
            t=\left\lceil\sqrt{(1+Q/m)\,Q/\ln Q}\right\rceil
\]
primes at most \(Q\). Under the hypotheses on \(R\),
\(1+Q/m=o(t)\) and \(t=o(Q/\ln Q)\). For every fixed
\(0<\varepsilon<1\), the prime number theorem gives
\((\varepsilon+o(1))Q/\ln Q\) primes in \([(1-\varepsilon)Q,Q]\).
Thus this choice exists for all sufficiently large \(n\), and the
smallest prime selected is \((1-o(1))Q\).

Fix the input and one rank threshold, in the translated coordinates of
Section~\ref{sec:p1-heights}. Before any pass let \(e=x-b\), whose
support lies in \(n\) consecutive positions, with
\(\sum_i e_i=0\) and \(\sum_i|e_i|^2\le n\). Immediately after sorting
at gap \(h\), its signed error on residue \(s\) is
\(z_s=\sum_{i\equiv s\bmod h}e_i\). Fourier orthogonality gives
\[
 V_h=\frac1h\sum_{s=0}^{h-1}z_s^2
      =\frac1{h^2}\sum_{a=1}^{h-1}|P_e(a/h)|^2 .
\]
All fractions in these sums over the chosen primes are reduced and
distinct. Their pairwise circular separation is at least \(1/Q^2\).
Lemma~\ref{lem:p1-sampling} therefore gives, uniformly in the input
and threshold,
\[
 \mathbb E_h V_h
 \le \frac{(Q^2+4n)n}{t\,(\min h)^2}
 = O\!\left(\frac{m^2(1+Q/m)}{t}\right)=o(m^2).
\]
Both the sorted target and the compressed threshold word are initial
segments on each chain. Their total Hamming error divided by \(h\)
is \(\sum_s|z_s|/h\le\sqrt{V_h}\). If \(A_h\) is the permutation after
the first pass, summing over the \(n\) thresholds consequently gives
\(\mathbb E_h[F(A_h)/h]=o(nm)\). This sum uses the same draw of \(h\)
at every threshold.

Append fresh batches starting at scale \(S=h\). By the telescoping
estimate in Proposition~\ref{prop:p1-total}, conditional on
\((A_h,h)\) their expected cost, including the final insertion, is
\(O(n\log(2h)+F(A_h)/h)\). Every later gap is strictly below \(h\);
if the initial gap is \(1\), the table ends there. All choices can
be sampled before the input is given. The mean suffix cost is
\(o(nm)\), while the first pass costs at most
\((1+o(1))n^2/(2Q)\). This proves the first assertion.

For the deterministic upper bound with \(Q\ge2\), take \(Q\) itself
as the first gap. Proposition~\ref{prop:p1-restart} supplies a fixed
suffix with uniform-input mean \(O(n(\log Q+\sqrt m))\), by averaging
the restart sampler over its tables. The first pass has mean at most
\(K_Q/2+n\). Conversely, a table starting at \(2\le h\le Q\) incurs
at least \(K_h/2\) in its first pass and
\(\Omega(n(\log h+\sqrt{n/h}))\) in its suffix by the same proposition.
Writing \(y=Q/h\ge1\), the excess of \(n^2/(4h)\) over \(n^2/(4Q)\)
is \(nm(y-1)/4\ge n\ln y/4\). Combining these bounds gives an excess
of at least \(c n(\log Q+\sqrt m)-O(n)\) for an absolute \(c>0\).
The factor \(\log Q+\sqrt m\) tends to infinity uniformly in
\(2\le Q<n\), so the \(O(n)\) term is absorbed. If the table starts at
\(1\) and \(Q\ge2\), its first-pass mean alone exceeds \(n^2/(4Q)\)
by \(\Omega(n^2)\) for large \(n\). Finally \(Q=1\) permits only the
single pass, of mean \(K_1/2+O(n)=n^2/4+O(n)\).
\end{proof}

\begin{corollary}\label{cor:p1-cap-necessity}
For any integer sequence \(2\le Q<n\), the optimal worst-input expected cost of a random table is asymptotic to \(n^2/(2Q)\) if and only if \(Q\to\infty\) and \(n/(Q\log n)\to\infty\).
\end{corollary}
\begin{proof}
Write \(K_g=\sum_{j\ge1}(n-jg)_+\) for the number of pairs in all \(g\)-chains and \(m=n/Q\). Uniformly for integer \(g\ge1\), \(K_g=n^2/(2g)+O(n)\), including \(g\ge n\). We first show that every law on tables costs at least \(n^2/(2Q-1)-O(n)\) in expectation on some fixed permutation. Use the descending permutation with probability \(\lambda=(2Q-3)/(2Q-1)\). Otherwise give the \(Q\) residue classes disjoint consecutive rank intervals in a uniformly random order, of lengths equal to their respective class sizes, and fill each class in descending order. This law on inputs is independent of the table.

Fix any table and call its first gap \(p\). If \(p=Q\), both parts of the mixture pay \(K_Q\) shifts at the first pass. Under the second part, the next gap \(h<Q\) incurs at least \((K_h-K_{\mathrm{lcm}(h,Q)})/2\) expected shifts, by counting pairs in distinct rank intervals. Writing \(d=\gcd(h,Q)\), we have \(h\le Q-d\), so this charge is at least \(n^2/(4Q)-O(n)\). If \(p<Q\), the descending permutation pays \(K_p\) and the other law pays at least \(K_p/2\) on the initial pass alone. Every pair in different intervals is inverted with probability \(1/2\), and every pair in the same interval is inverted. The two branches thus give, respectively,
\[
 \frac{n^2}{2Q}+(1-\lambda)\frac{n^2}{4Q}-O(n),\qquad
 (1+\lambda)\frac{n^2}{4(Q-1)}-O(n).
\]
Both equal \(n^2/(2Q-1)-O(n)\). Averaging first over the fixed input law proves the assertion for random tables. This excludes convergence to \(n^2/(2Q)\) along any subsequence of bounded \(Q\).

Now suppose \(m\le K\ln n\) along a subsequence for a fixed \(K\), and that the optimum is \((1+o(1))nm/2\). For an optimal law the mean on uniform inputs is then \(O_K(n\log n)\). By Proposition~\ref{prop:p1-scan-budget}, its expected number of insertions with a nonempty preceding chain segment is at least \(c_K n\ln n\). On the descending permutation the first pass pays \(K_p\ge nm/2-O(n)\). The later passes still pay for all but at most \(n\) of these insertions. The sum exceeds \(nm/2\) by at least \(c_K n\ln n-O(n)\), contradicting the assumed asymptotic. The preceding theorem proves sufficiency.
\end{proof}
\section{Scope and further questions}\label{rew:scope}
The optimal expected order concerns distinct-key comparisons in ordinary
Shellsort with tables chosen independently of the input. The fixed-input
randomized guarantee, the fixed-table uniform-average guarantee, and
the worst-case cost of a realized table have different quantifiers.
The constructions and extraction arguments retain those distinctions.

The comparison bounds establish asymptotic optimality, not a favorable
leading constant for unrestricted practical sorting. The deterministic
preprocessing is subexponential and is performed separately for each
length. A polynomial-time deterministic construction with the same
average guarantee is not obtained here. The extracted tables also need
not be truncations of one infinite increment sequence.

The conditional batch theorem is useful beyond the full permutation
space because it holds for every actual entrance state and at every
scale. Its displacement and gap-cap consequences illustrate that
flexibility. A tight general dependence on a prescribed pass budget,
and the construction of asymptotically optimal fixed tables for the
worst input, require additional arguments. Neither follows merely
from an optimal unrestricted average order.

\appendix
\section{An exact deterministic selector}\label{rew:exact-selection}
This appendix retains the direct construction underlying the earlier
subexponential preprocessing bound. It is self-contained relative to
the batch theorem and the sorted-chain restart estimate. The faster
construction in Section~\ref{rew:construction} uses the companion
complete-mean oracle instead. The two preprocessing bounds should not
be confused with the number of comparisons performed while sorting.

\begin{proposition}\label{prop:p1-selection}
For uniform input, a deterministic table with $\Theta(n\log n)$ mean comparisons and $O(\log n)$ passes can be constructed in
\[
   \exp\!\left(O\!\left(\frac{n\log\log n}{(\log n)^2}\right)\right)
\]
bit operations and polynomial working space.
\end{proposition}
\begin{proof}
For large $n$ put $q=\lfloor\log_2 n\rfloor^2$ and $g=\lceil n/q\rceil$.
Begin with the gaps $g2^i3^j<n$, for nonnegative $i,j$, in decreasing order. This scaled Pratt prefix ends at $g$ and only permutes keys in their original $g$-chains. It therefore yields exactly the array obtained by sorting each $g$-chain. There are $O(\log^2 q)$ passes. Before a pass $t$, the array is ordered at distances $2t$ and $3t$, with conditions at distances at least $n$ vacuous. Since every integer at least two is a nonnegative combination of two and three, only adjacent positions of a $t$-chain can be inverted. Each pass thus costs at most $2n$ comparisons \cite{pratt}.

By the threshold estimate in Proposition~\ref{prop:p1-restart}, starting the remaining batches at scale $S=g$ gives mean initial potential $96\mathbb EF/g=O(n\sqrt{n/g})=O(n\log n)$. In fact, the lower bound there shows that any such pure chain preparation followed only by smaller gaps requires $g=\Omega(n/\log^2 n)$ to attain $O(n\log n)$ total comparisons. All further gaps in our construction are strictly smaller than $g$.

To choose these batches deterministically, fix the previously selected suffix prefix $G$ after $g$ and a legal next batch $\beta$ ending at $h$. Writing $\ell_a$ for the length of chain $a$, enumerate vectors $k=(k_a)$ with $0\le k_a\le\ell_a$. Let $r=\sum_a k_a$ and let $X(k)$ contain the first $k_a$ positions of each chain. With $I_r=\{0,\ldots,r-1\}$, compute the rational score
\[
 \frac{1}{h}\sum_k
 \frac{\prod_a\binom{\ell_a}{k_a}}{\binom{n}{r}}\,
       \big|T_{G,\beta}X(k)\mathbin{\triangle}I_r\big|.
\]
Here $T_{G,\beta}$ moves low keys to the front of each chain along $G$ and $\beta$. For each fixed $r$ the weight is the probability of precisely this vector under a uniform $r$-subset. Thresholding commutes with the fixed passes, so the score equals $\mathbb E_\Pi F(A')/h$. Choose its minimum with a fixed lexicographic tie rule. If $\bar w$ denotes the mean entrance value of $F/(nS)$, the minimum score divided by $n$ is at most $2^{14}\sqrt{\bar w}$ by Proposition~\ref{prop:p1-batch} and concavity. The mean batch cost is at most $4n+32n\bar w$ for every candidate. The same potential calculation as in Proposition~\ref{prop:p1-total} telescopes, including the final $1$-pass. The prefix contributes $O(n\log^2 q)$ comparisons; the suffix contributes $O(n\log n)$. The decision-tree lower bound gives the matching order.

There are at most $(q+1)^g$ vectors, $O(n^3)$ candidates per batch, and $O(\log n)$ batches. Generating one vector, replaying its binary history and accumulating its weighted score require polynomial space and polynomially many bit operations per vector. The denominator $h\,n!$ suffices since every $\binom nr$ divides $n!$. The total number of bit operations has the stated order. Finitely many small lengths can use the single pass $1$.
\end{proof}

\section{Finite-support samplers and necessary randomness}\label{rew:randomness}
A single average-optimal table and a finite distribution that is good
for every fixed input are different objects. The constructions below
address the latter. Deterministic extraction of one table in
Section~\ref{rew:construction} does not improve these list bounds.

\subsection{A finite list from the basic sampler}
\begin{corollary}\label{cor:p1-bits}
For each \(n\ge2\) one can construct a list of \(M=O(n^{3/2}/(\log n)^3)\) tables from the support of \(\mathcal D_n\). A uniform list entry costs \(\Theta(n\log n)\) expected comparisons on every fixed input. Its index uses at most \(\tfrac32\log_2 n-3\log_2\log_2 n+O(1)\) fair bits. List construction takes \(2^{n+O((\log n)^2)}\) bit operations and polynomial working space. Every table in the original support costs \(O(n^{3/2})\) comparisons on every input.
\end{corollary}
\begin{proof}
Fix any binary word \(x\) of length \(n\). The target has all its ones first. For a sequence of batch choices let \(d_j\) be the Hamming error divided by the entrance scale \(S_j\), with \(0\le j\le T\), where \(T\le b=b(n)\) is the number of batches and \(d_T\) refers to the state before the final insertion pass. Set
\[
 Z(x)=\sum_{j<T}d_j+2d_T .
\]
Equation~\eqref{eq:p1-high} and the threshold drift proved immediately after it give \(\mathbb E[d_{j+1}\mid{\rm history}]\le a\sqrt{d_j}\) for each active batch, where \(a=2^{14}\). Summing \(2\mathbb E[d_{j+1}\mid{\rm history}]-d_j\le a^2\) over the active batches telescopes to \(\mathbb EZ(x)\le 2d_0+a^2b=O(\log n)\). For a permutation with threshold words \(x_r\), the batch comparison bound and the final scale \(S_T<48\) give
\begin{equation}\label{eq:p1-word-comparisons}
 C\le (4b+1)n+48\sum_{r=1}^n Z(x_r).
\end{equation}

Every realization also satisfies \(Z(x)\le D=8\lceil\sqrt n\rceil\). Indeed, \(d_0\le1\). In a later state of scale \(S\), the preceding preparation at base \(B\) had at most \(B\lfloor B/2\rfloor\) mismatched sites by the height bound in Section~\ref{sec:p1-heights}. The intervening final gap \(S\ge3B/4\) cannot increase this number. Thus \(d_j\le\min(n/S,8S/9)\) at every later entrance, including the terminal state. Above \(\sqrt n\) sum \(n/S\) backwards from the last such scale. Below \(\sqrt n\) sum \(S\) forward from the first such scale. In both sums the ratio is at most \(7/16\). Allowing for the initial and the twice-counted terminal state gives \(Z(x)\le D\). Equation~\eqref{eq:p1-word-comparisons} now gives the claimed worst-input bound for each table.

A large \(Z(x)\) is rare for each fixed word. For this estimate put \(d_j=0\) after \(T\). On an active batch, Hamming error never increases and \(S_{j+1}\ge S_j/4\), so \(d_{j+1}\le4d_j\). For every real \(\lambda\ge1\) the conditional drift gives
\[
 \mathbb E[d_{j+1}^{\lambda}\mid{\rm history}]
       \le a4^{\lambda-1}d_j^{\lambda-1/2}.
\]
The same inequality holds when the next value is zero. Jensen's inequality and induction give \(\mathbb E d_j^\lambda\le(a4^{\lambda-1})^{2\lambda}\) for all \(j\). Applying Markov's inequality with \(\lambda=(\log z)/(4\log4)\) and summing over \(j\le b\) gives, for all sufficiently large \(z\),
\[
 \Pr\{\max_{j\le b}d_j>z\}
       \le(b+1)\exp[-(\log z)^2/(16\log 4)] .
\]
Here and below unqualified logarithms are natural. Since \(Z\le(b+2)\max_jd_j\), for sufficiently large \(n\)
\[
 \Pr\{Z>D/(\log n)^2\}\le \exp[-(\log n)^2/400].
\]
Indeed the logarithm of \(D/((b+2)(\log n)^2)\) is at least \((\log n)/3\) eventually, and the factor \(b+1\) is absorbed by the stated constant.

Put \(l=\lfloor\log_2 n\rfloor\), \(t=\max(1,\lfloor l^2/2^{16}\rfloor)\), and \(P(x)=(1+Z(x)/D)^t\). Uniformly in \(x\),
\[
              \mathbb E P(x)\le 1+O(t\log n/D).
\]
On \(Z\le D/t\) this follows from \(P(x)\le\exp(tZ/D)\), the chord bound on the exponential on \([0,1]\), and the bound on \(\mathbb EZ\). On \(Z>D/t\) the multiplier is at most \(e^t\). The preceding tail bound applies since \(t\le(\log n)^2\) for large \(n\), and \(t\le(\log n)^2/1000\) eventually.

Choose \(M\) to be the least power of two at least \(\max(1,nD/(tl))\).
Start with unit weights on all \(2^n\) words. At each selection enumerate complete legal batch trajectories and choose one minimizing \(\sum_x w_x P(x)\). A trajectory specifies the batch boundaries as well as the gaps. Record its gap table and multiply each \(w_x\) by its multiplier \(P(x)\). The preceding expectation bound shows that after \(M\) selections the total weight is at most \(2^n\exp(O(Mt\log n/D))\). On the other hand, the weight of each individual word is at least \(\exp((t/(2D))\sum_{i=1}^M Z_i(x))\), since \(\log(1+v)\ge v/2\) for \(0\le v\le1\). Taking logarithms gives
\[
    M^{-1}\sum_{i=1}^M Z_i(x)=O(nD/(tM)+\log n)=O(\log n)
\]
simultaneously for all words. Equation~\eqref{eq:p1-word-comparisons} proves the upper bound for every permutation. The scan lower bound holds on each trajectory. Entries may repeat.

There are \(n^{O(\log n)}\) complete trajectories. To evaluate a candidate, enumerate the \(2^n\) words and replay the stored trajectories on each word to obtain its weight. All errors divided by their integer scales can be summed exactly with denominator \(n!\). In any candidate score, the products of multipliers have the common denominator \((D\,n!)^{tM}\), whose bit length is polynomial in \(n\). Consequently each word and trajectory require polynomially many bit operations and one need only store the selected trajectories and polynomially many working bits. This proves the preprocessing and index-length bounds.
\end{proof}

\subsection{Insertion records and an entropy lower bound}
For any fixed $c>0$, a table of $p\le c\log n$ passes requires $\Omega_c(n\log n)$ successful shifts on average over uniform inputs. To see this, use the insertion records of Jiang, Li and Vit\'anyi \cite{jlv}. For each pass and each array position, record the number of predecessors crossed by the key inserted there, with zero for a chain's first position. These $np$ nonnegative integers sum to the number of shifts. From the final sorted array, undo the passes and their insertions in reverse order. At chain position $j$, a record of $d$ tells us to move the key now at $j-d$ back to $j$, shifting the intervening keys one place to the left. Thus distinct inputs give distinct records.

At most $\binom{np+m}{m}$ records have sum at most $m$. With natural logarithms and $m=\lfloor\eta n\log n\rfloor$, the logarithm of this count is at most $\eta n\log n\,\log(e(1+c/\eta))$, by the binomial bound. Choose $\eta>0$ so that $\eta\log(e(1+c/\eta))<1/2$. Since $\log(n!)=n\log n-O(n)$, the fraction of inputs with at most $m$ shifts tends to zero. This proves the stated average lower bound and applies to every table in the support of $\mathcal D_n$.

\begin{proposition}\label{prop:p1-entropy}
Let $H$ be any random table from $\mathcal H_n$, independent of the input, with $\max_A\mathbb E C(H,A)\le K n\log n$ for a fixed $K$. Its Shannon entropy in bits is $\Omega_K(\sqrt{\log n})$.
\end{proposition}
\begin{proof}
Every gap below $n/2$ costs at least $n/2$ comparisons on every input. Thus the expected number of these gaps is at most $2K\log n$. By Markov's inequality, tables with at most $4K\log n$ such gaps carry at least half of the probability mass.

Fix one of these tables $H_0$. Poonen's pass-sensitive lower bound \cite[Theorem~3]{poonen} applies with the number of gaps strictly below $n/2$. It supplies an input requiring $n\exp(\Omega_K(\sqrt{\log n}))$ comparisons for $H_0$. If $p=\Pr(H=H_0)>0$, the contribution of this atom to the pointwise expectation is bounded by $K n\log n$. Consequently $p\le\exp(-\Omega_K(\sqrt{\log n}))$ for sufficiently large $n$. Summing $p\log_2(1/p)$ over the tables of total mass at least one half proves the result.
\end{proof}

In particular, a sampler using at most $b$ fair bits has entropy at most $b$. The proposition gives an $\Omega_K(\sqrt{\log n})$ lower bound on this bit budget. Corollary~\ref{cor:p1-bits} uses a finite list from the original sampler. For a modified sampler, Theorem~\ref{thm:p1-backbone} reduces the required index length to \(\log_2 n+O(\sqrt{\log n})\).

\section{Random tables with a uniform worst-case bound}\label{sec:p1-backbone}

It is possible to impose a deterministic worst-case guarantee on every table
while retaining the fixed-input expectation.  The construction uses a
two-generator set whose gaps have bounded density on each factor-four
interval.  Poonen used two-generator sets to bound the worst cost with a
prescribed number of passes \cite[Theorem~1]{poonen}.  Here their spacing
also controls the distribution of the final gap in each random batch.

\begin{theorem}\label{thm:p1-backbone}
For each fixed \(\varepsilon>0\) there is an input-independent distribution
of decreasing tables such that, for any fixed permutation \(P\),
\(\mathbb E_H C(H,P)=\Theta_\varepsilon(n\log n)\).
Every realization has \(O_\varepsilon(\log n)\) passes and satisfies
\[
 \max_P C(H,P)\ \le\
 n\,2^{\varepsilon\sqrt{\log_2 n}+O_\varepsilon(\log\log n)}.
\]
A uniform list distribution attaining both guarantees requires at most
\(\log_2 n+\varepsilon\sqrt{\log_2 n}
+O_\varepsilon(\log\log n)\) fair bits per sort. The list can be
constructed in \(\exp(O_\varepsilon(n\log\log n/\log n))\) bit operations
and polynomial working space.  The direct exact selector also constructs a single deterministic table
with this worst-case guarantee and mean \(\Theta_\varepsilon(n\log n)\)
under the uniform permutation law in
\(\exp(O_\varepsilon(n\log\log n/(\log n)^2))\) bit operations and
polynomial working space.
\end{theorem}

The stated direct-selection bound records the self-contained method
proved below. Corollary~\ref{rew:fast-backbone} improves the deterministic
single-table preprocessing bound to $\exp(n^{2/3+o(1)})$ while retaining
the same guarantees. It does not change the list-construction bound.

\begin{proof}
Fix an integer \(d\ge1\). Write \(l=\log_2 n\),
\(k=\lceil\sqrt{l/d}\rceil\), \(a=2^k\), \(b=2a-1\), and put
\[
 {\cal G}=\{a^i b^j<n:i,j\ge0\},\qquad K=\lceil d k\rceil+1.
\]
All asymptotic estimates below allow constants depending on \(d\).
Since \(j<dk\), the nominal binary logarithm \(e=ki+(k+1)j\)
has at most \(d+1\) representations: it specifies \(j\bmod k\).
The exact binary logarithm is \(e+j\log_2(1-2^{-k-1})\), which lies
between \(e-1/2\) and \(e\) for all sufficiently large \(n\).
Thus each interval \([u,4u]\) contains at most \(D=3(d+1)\) elements of
\({\cal G}\). In particular \(|{\cal G}|=O_d(l)\).
Finitely many smaller lengths can be absorbed in the constants.

We will start the random batches at an integer \(g\). For now take
\(g=\lceil n/\lfloor l\rfloor\rceil\). First apply the scaled Pratt prefix
consisting of the gaps \(g2^i3^j<n\). As in
Proposition~\ref{prop:p1-selection}, this sorts the \(g\)-chains at cost
\(O(n\log^2(2n/g))\), with at most \(2n\) comparisons per pass.
Below \(g\) include exactly the members of \({\cal G}\) and the random gaps
specified next, sorted together with repetitions removed.

At scale \(S\ge48\) draw \(B,U\) with their original joint law. Partition
the integers in \([3B/4,7B/8]\) according to
\[
 {\cal J}(h)=\{v\in{\cal G}:h<v<S\}.
\]
All candidate gaps belong to \([S/4,S)\); their nested sets
\({\cal J}(h)\) take at most \(D+1\) different values. Take a class of
largest cardinality, using its smallest member to break ties. Execute the
decreasing union of its common set \({\cal J}\) with
\(\{B,B+1,B+U\}\). Draw \(h\) uniformly in that class, execute the
\(h\)-pass and set \(S=h\). If \(h\in{\cal G}\), this probe performs
its unique required pass. At \(S<48\), execute the remaining members of
\({\cal G}\) strictly below \(S\), including the final \(1\)-pass, unless
it was already performed. The scales and gap choices depend only on fresh
integer draws and earlier scales. In particular, all can be generated
before the input is seen.

The prepared threshold word, conditional on its entrance and on \(B,U\),
is fixed before the probe is sampled. It satisfies the same three
directional orders, mass bound and height bound as in
Section~\ref{sec:p1-heights}; complete passes preserve established gap
orders and cannot increase the threshold mismatch. The probe's conditional
mass at an individual integer is at most \(16(D+1)/B\). In the frequency
argument, the original bound \(16/B\) totals the contributions of the
possible multiples of a given denominator. Keeping the seminorms of
\eqref{eq:p1-bands}, the modified probe law gives
\[
       \mathbb E V_h\le (D+1)\sum_Q\mathcal B_Q(e)^2
\]
in place of \eqref{eq:p1-energy}. Lemma~\ref{lem:p1-phase} uses the original joint law
of \(B,U\), which is unchanged. All subsequent bounds on the prepared
layers are uniform in their choice for a given \(B,U\).
Consequently the normalized in- and out-error \(d_0=m_0/S\),
\(d'=m'/h\) of a fixed threshold satisfies
\[
 \mathbb E[d'\mid\text{entrance}]\le A_d\sqrt{d_0},
 \qquad A_d=2^{14}\sqrt{D+1}.
\]
This also holds for the average over all thresholds by concavity.
There are at most \(D+4\) passes of size at least \(S/4\) in an active
batch. Lemma~\ref{lem:p1-comparison} bounds their combined cost by
\((D+4)(n+8F/S)\). At the terminal scale the remaining cost is at most
\(47n+94F\), since there are at most 47 passes and every gap is
at least one.

For later use let \(Z\) for a single word be the sum of \(m/S\) over all
batch entrances, including the terminal one. Write \(J=2+\lceil l\rceil\).
There are at most \(J\) entrances. Summing
\(2\mathbb E[d'\mid\text{entrance}]-d_0\le A_d^2\) up to termination
gives \(\mathbb EZ\le 2m_{\rm in}/g+J A_d^2\).
Here \(m_{\rm in}\le n\) and \(n/g=O(l)\). The batch and terminal
comparison bounds, together with \(F=\sum_r m_r\), give
\[
 C(H,P)\le C_d\bigl(nJ+\textstyle\sum_{r=1}^n Z(x_r)\bigr),
 \tag{*}
\]
where \(x_r\) is the threshold word after the scaled Pratt prefix.
This includes the prefix cost, since \(\log^2(2n/g)=O(l)\).
The expectation in \((*)\) is \(O_d(nl)\) for every input. Also
\(S/4\le h\le7S/16\), so the run starting from
\(g=\lceil n/\lfloor l\rfloor\rceil\) contains
\(\Omega(\log n)\) probes costing at least \(n-h\) each. This proves
the matching lower bound on every realized run.

For the deterministic worst bound consider first an actual target
\(1\le h<g/b\). Let \(I\) be the smallest integer with \(a^I>h\);
then \(I\le K\). For \(0\le i<I\) take \(v_i=a^i b^{j_i}\), with
\(j_i\) the smallest nonnegative integer making \(v_i>h\).
All of \(a^I,v_0,\ldots,v_{I-1}\) lie in \((h,bh]\subset(h,g)\)
and have already been executed. For each residue modulo \(a^I\),
choose digits \(c_i\in\{0,\ldots,a-1\}\) in increasing order of \(i\)
so that \(\sum_{j\le i}c_jv_j\) has the prescribed residue modulo
\(a^{i+1}\). At each step \(v_i/a^i\) is invertible modulo \(a\).
Every residue thus has a nonnegative representative bounded by
\((a-1)\sum_i v_i\le abKh\). Adding copies of \(a^I\) proves that
every integer distance at least \(abKh\) is ordered, by transitivity
and preservation of the earlier gap orders. The number of inverted
predecessors of each inserted key is then at most \(abK\).
At a target \(h\ge g/b\) below the prefix the trivial bound
\(n/h\le bn/g\) on this number suffices. There are \(O_d(l)\) total
passes. Since \(ab<2^{2k+1}\) and \(n/g=O(l)\), the maximum cost is
\[
       n\,2^{(2/\sqrt d)\sqrt l+O_d(\log(l+1))}.
\]
Take \(d\ge4/\varepsilon^2\). For comparison, Poonen's pass-sensitive
lower bound \cite[Theorem~3]{poonen} implies that every one of these
\(O_\varepsilon(\log n)\)-pass tables admits an input requiring
\(n\exp(\Omega_\varepsilon(\sqrt{\log n}))\) comparisons.

We give the deterministic list construction explicitly. At any entrance
with \(S<g/b\), the preceding residue argument with \(h=S\) shows that
all physical distances at least \(abKS\) are ordered. If a threshold
word differs from its sorted target, any misplaced one and any
misplaced zero form an inversion across the target cut. Thus each
misplaced site is within \(abKS\) of the cut and \(m/S\le2abK\).
At \(S\ge g/b\) use \(m/S\le bn/g\). In particular
\[
 0\le Z(x)\le E:=J\big(2abK+b\lceil n/g\rceil\big)
\]
for every word and every trajectory. The number of words possible
after the initial prefix is
\(N_*=\prod_{u=0}^{g-1}(\ell_u+1)\), where \(\ell_u\) is the length
of chain \(u\). A vector of counts specifies the word uniquely,
including its total number of ones. Write
\(H_*=\max(1,\lceil\log_2 N_*\rceil)\); then \(H_*\le n\) and
\(H_*=O(n\log\log n/\log n)\).

Begin with weight one on each of these words. Repeatedly choose a full
legal batch trajectory minimizing \(\sum_x w_x Z(x)\), record its gap
table, and multiply each \(w_x\) by \(1+Z(x)/E\). Since for each word
\(\mathbb EZ(x)=O_d(J)\), the total weight after \(M\) choices is at
most \(N_*\exp(O_d(MJ/E))\). Also each individual log weight is at
least \((\ln 2)\sum_{i\le M}Z_i(x)/E\). Choose \(M\) as the smallest
power of two at least \(\max(1,H_*E/J)\). The average \(Z_i(x)\)
is \(O_d(J)\) simultaneously for all the words. Inequality \((*)\)
therefore holds with pointwise expected cost \(O_d(n\log n)\) for a
uniform list index. Its length in bits is at most
\(l+(2/\sqrt d)\sqrt l+O_d(\log(l+1))\). List entries may repeat.

All choices can be made with integer arithmetic and rational scores.
There are \(n^{O(\log n)}\) complete candidate trajectories. For any
candidate, stream the \(N_*\) count vectors and obtain their current
weights by replaying the previously selected trajectories. Each \(Z\)
has denominator dividing \(n!\), and the product denominator divides
\((E\,n!)^M\). Its bit length is polynomial in \(n\), as is the number
of stored gaps across the entire list. The bit-operation count is
\(N_*\,n^{O(\log n)}=\exp(O_d(n\log\log n/\log n))\), with polynomial
working space.

Finally, for deterministic selection under the uniform permutation law
use \(g=\lceil n/\lfloor l\rfloor^2\rceil\). The worst bound above
continues to hold, since \(n/g=O(l^2)\). Proposition~\ref{prop:p1-restart}
gives \(\mathbb E_\Pi F/g=O(n\sqrt{n/g})=O(n\log n)\) after the prefix.
Apply the exact count-vector score of Proposition~\ref{prop:p1-selection}
to the modified candidates \((B,U,h)\), including the fixed intermediate
gaps in each replay. A minimizing candidate has expected outgoing
\(F/(nh)\) at most \(A_d\sqrt{\mathbb E_\Pi F/(nS)}\).
The preceding conditional drift summation, applied to the mean over
thresholds and over \(\Pi\), pays for all of \((*)\), starting with
this mean initial error. The number of count vectors is now
\(\exp(O(n\log\log n/(\log n)^2))\); at each batch only \(O(n^3)\)
candidates are scored. Their rational weights and the space bounds are
the same as in Proposition~\ref{prop:p1-selection}. This proves the
last assertion, including its lower bound by the comparison
decision tree.
\end{proof}

\end{document}